\documentclass[twocolumn,prl,aps,showkeys]{revtex4-2}
\usepackage{amsmath}
\usepackage{amsbsy}
\usepackage{latexsym,epsfig,graphicx}
\usepackage{dcolumn}
\usepackage{subfigure}
\usepackage{color}
\usepackage{bm}
\usepackage{mathrsfs}
\usepackage{amsfonts}
\usepackage{amssymb}
\usepackage{xspace}
\usepackage{epstopdf}
\graphicspath{{figures/}}
\usepackage{tabularx}
\usepackage{longtable}
\usepackage{amsbsy}
\usepackage{float}
\usepackage{dcolumn}
\usepackage{subfigure}
\usepackage{comment}
\usepackage{bm}
\usepackage{mathrsfs}
\usepackage{amsfonts}
\usepackage{braket}
\usepackage{amssymb}
\usepackage{xspace}
\usepackage{epstopdf}
\usepackage{tabularx}
\usepackage{longtable}
\usepackage[colorlinks=true, letterpaper=true, pdfstartview=FitV, linkcolor=blue, citecolor=blue, urlcolor=blue]{hyperref}
\usepackage[normalem]{ulem}
\begin{document}
\title{Fast and robust implementation of three-qubit quantum gates via an auxiliary level of Rydberg atoms}
\author{Guan-Qiang Li}
\thanks{Contact author: liguanqiang@sust.edu.cn}
\author{Ya-Feng Xue}
\author{You-Jiao Dong}
\author{Chun-Yang Ren}
\author{Ping Peng}
\affiliation{School of Physics and Information Science, Shaanxi University of Science and Technology, Xi'an 710021, China}

\begin{abstract}
Neutral Rydberg atomic systems have emerged as one of the leading platforms for the realization of scalable quantum computing. In this paper, we propose a scheme for constructing three-qubit quantum gates based on the Rydberg antiblockade effect. By introducing an intermediate-energy level $|A\rangle$ to counteract the Stark shift and combining it with the modified antiblockade condition $V = \Delta_R - (3\Omega_1^2 + \Omega_0^2)/(12\Delta_R)$, an effective Hamiltonian containing only off-diagonal couplings is obtained. By adjusting the Rabi frequency ratio $\Omega_0/\Omega_1$ on the control and target atoms, the controlled-controlled NOT (CCNOT, also known as the Toffoli), controlled-controlled phase (CCZ), and controlled-controlled Hadamard (CCH) gates can be realized within the same physical framework. Numerical simulations show that, with the introduction of the auxiliary level, the fidelities of all three gates exceed $0.999$, and the gate durations are significantly reduced. By dynamically adjusting the detuning to match the modified antiblockade condition, the scheme exhibits exceptional robustness against fluctuations of the Rydberg interaction. The effect of dissipative processes in the system is analyzed via the Lindblad master equation, and the results demonstrate that all three gates maintain high performance within the typical range of experimental parameters. Our findings may help inform the design and optimization of programmable quantum computing platforms with neutral atoms.
\end{abstract}

\maketitle
	
\section{I. Introduction}
As one of the leading candidate platforms for scalable quantum information processing, neutral Rydberg atomic systems offer significant advantages in the construction of quantum gates. Rydberg atoms possess large electric dipole moments \cite{saffman2010quantum}, giving rise to strong dipole-dipole or van der Waals interactions that can reach hundreds of megahertz and support fast quantum gates on the submicrosecond timescale \cite{jaksch2000fast,bluvstein2022multiplexing}. The interaction strength can be precisely controlled by adjusting the interatomic distance, providing great flexibility for constructing scalable multiqubit systems \cite{browaeys2020many}. Meanwhile, the coherence time of hyperfine ground states can reach seconds, far exceeding typical gate operation times, which enables exceptionally high-fidelity operations \cite{henriet2020quantum,singh2025development}. In addition, optical tweezers and optical lattices allow the trapping of hundreds of individually controlled atoms with highly homogeneous energy levels, eliminating the fabrication variations common in superconducting qubit systems \cite{graham2019multi,evered2023high}.
	
The Rydberg blockade effect is one of the fundamental mechanisms for implementing quantum gates in Rydberg atomic systems \cite{jaksch2000fast,saffman2010quantum}. When two atoms are simultaneously excited to the Rydberg states, the strong dipole-dipole or van der Waals interaction induces a large energy shift of the doubly excited state, which detunes it far from the laser resonance and prevents both atoms from being excited simultaneously \cite{urban2009observation, browaeys2016experimental}. In contrast to the blockade effect, the Rydberg antiblockade effect also offers a powerful route for gate implementation \cite{ates2007antiblockade,amthor2010evidence}. When the interaction-induced energy shift can exactly compensate the laser detuning, the otherwise blocked collective excitation channel can be reopened and the coherent excitation of multiple atoms to the Rydberg states can be allowed \cite{SuSL2016, su2017fast, su2020rydberg}. This effect enables coherent control of atomic excitation through precise matching of laser parameters and interaction energies, providing an important tool for preparing quantum gates and entangled states~\cite{shao2017dissipative}. Despite these advances, constructing quantum gates that simultaneously achieve high fidelity, short operation times, and good scalability remains a key challenge in neutral-atom quantum computation.
	
In the realistic constructions of quantum circuits, three-qubit controlled-phase gates serve not only as essential building blocks for reversible computation and quantum error correction \cite{shi2003both,jones2013low}, but also have potential applications in reducing the depth of Grover's search, Shor's factorization, and other quantum algorithms \cite{nikolaeva2025scalable,li2024toffoli,zhang2025optimization,saffman2016quantum}. Compared with two-qubit gates, the experimental implementation of three-qubit quantum gates generally requires more complex coupling paths and stricter phase control \cite{roy2022implementation,goss2024high}. Therefore, it is increasingly important to realize single-step, high-fidelity three-qubit controlled quantum gates without unduly increasing pulse-sequence complexity. In the Rydberg atomic systems, various schemes for multiqubit quantum gates have been explored. For example, Shi designed the pulse sequences for Deutsch, Toffoli, and controlled-NOT (CNOT) gates based on the Rydberg blockade effect \cite{shi2018deutsch}. However, the scheme requires multiple pulse sequences, which leads to relatively long gate operation times and increases experimental complexity. Li \emph{et al.} realized a single-step controlled-controlled phase gate via an amplitude-modulated-field-induced antiblockade effect \cite{li2023one}, but this scheme is tailored specifically for the CCZ gate and lacks the flexibility to implement multiple three-qubit gates within the same platform. Beterov et al. demonstrated a fast three-qubit Toffoli gate using three-body F\"orster resonances \cite{beterov2018fast}, achieving a fidelity of $0.968$, which still leaves room for improvement; moreover, the scheme relies on precise tuning of the three-body resonance and is highly sensitive to parameter variations. Yin \emph{et al.} implemented a single-step Toffoli gate based on a nontraditional Rydberg pumping mechanism \cite{yin2020toffoli}, but the operation time is relatively long (about 7 $\mu$s), and the scheme is again designed exclusively for the Toffoli gate, lacking a universal framework for implementing multiple three-qubit gates.
	
Quantum gate schemes based on the Rydberg anti-blockade mechanism have been successfully applied to two-qubit gates \cite{wu2020resonant,su2017fast,su2017modified}. However, when extended to multiple qubits, the schemes still face several challenges, including an increase in the number of effective coupling channels \cite{wu2021resilient}, the accumulation of Stark shifts \cite{su2018one}, and the use of lengthy gate sequences \cite{yu2020spheroidal}. Based on the findings of the above studies, we propose a scheme for constructing three-qubit quantum gates based on the Rydberg antiblockade effect. By introducing an intermediate energy level $|A\rangle$ to counteract the unwanted Stark shifts and applying the modified antiblockade condition $V = \Delta_R - (3\Omega_1^2 + \Omega_0^2)/(12\Delta_R)$, an effective Hamiltonian containing only off-diagonal couplings is obtained. By adjusting the Rabi frequency ratio $\Omega_0/\Omega_1$ on the control and target atoms, the controlled-controlled NOT (Toffoli), controlled-controlled $\pi$ phase (CCZ), and controlled-controlled Hadamard (CCH) gates can be realized within the same physical framework. This provides a flexible implementation for programmable quantum computations. Numerical simulations show that the fidelities of all three gates exceed $0.999$, while the gate operation times are significantly reduced. For the Toffoli gate, the scheme based on a nontraditional Rydberg pumping mechanism proposed by Yin \emph{et al.} has an operation time of about $7~\mu$s \cite{yin2020toffoli}, and the scheme based on three-body F\"orster resonance proposed by Beterov \emph{et al.} has an operation time of less than $3~\mu$s with a fidelity of $0.968$ \cite{beterov2018fast}. In contrast, our Toffoli gate requires only $1.018~\mu$s and achieves a fidelity exceeding $0.999$. For the CCZ gate, the two-photon adiabatic passage scheme proposed by Pelegr\'i \emph{et al.} achieves a fidelity above $0.995$ in about $1.8~\mu$s \cite{pelegri2022ccz}. In comparison, our CCZ gate requires only $1.440~\mu$s and also reaches a fidelity of over $0.999$. Analysis based on the Lindblad master equation shows that all three gates maintain good performance within the typical range of experimental dissipation parameters. Furthermore, by dynamically adjusting the detuning $\Delta_R$ to match the modified antiblockade condition, the scheme exhibits exceptional robustness against fluctuations of the Rydberg interaction.
	
In the present article, we have presented a theoretical scheme with a clear physical picture and experimental feasibility for realizing fast, high-fidelity multiqubit controlled quantum gates of neutral atomic systems. The remainder of this article is organized as follows. Sec.~II introduces the model and laser configuration for the three-atom system. Sec.~III describes the scheme of the high-fidelity three-qubit quantum gates assisted by the intermediate energy level $|A\rangle$. The constructing process of the Toffoli, CCZ and CCH gates are demonstrated. Sec.~IV presents the numerical simulations and error analysis for the three quantum gates. Sec.~V gives our conclusions and discussion.
	
\begin{figure}[htbp]
\centering
\includegraphics[width=0.48\textwidth]{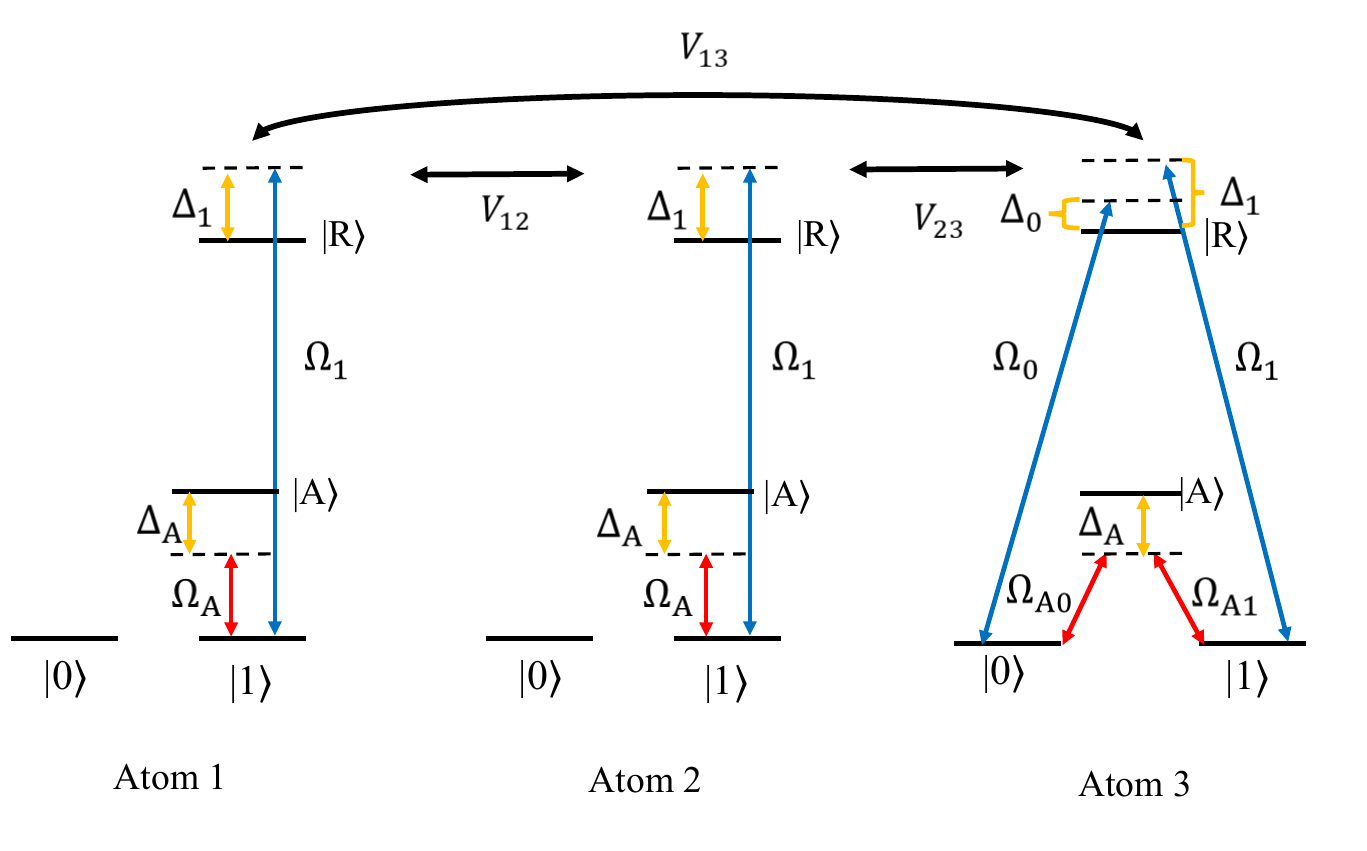}
\caption{Schematic diagram of three-qubit quantum gates with three Rydberg atoms radiated by the lasers. Atoms 1 and 2 represent the control atoms and atom 3 represents the target atom. The Rydberg interactions between the atoms are denoted by $V_{12}$, $V_{23}$ and $V_{13}$.}
\label{fig:laser_config}
\end{figure}
\section{II. Model of three-qubit quantum gates of three Rydberg atoms controlled by the external lasers}
\label{sec:model}
We consider three neutral Rydberg atoms trapped in optical tweezers and radiated by the extra controlled lasers. Each atom has four energy states including two ground states $|0\rangle$ and $|1\rangle$, one intermediate state $|A\rangle$, and one Rydberg state $|R\rangle$, as shown in Fig.~\ref{fig:laser_config}. The corresponding energies of these states are denoted by $\omega_0$, $\omega_1$, $\omega_A$, and $\omega_R$, respectively. This model can be realized for example using $^{133}$Cs atoms, where $|0\rangle$ and $|1\rangle$ correspond to the $6S_{1/2}$ hyperfine levels, $|A\rangle$ corresponds to the $6P_{1/2}$ level, and $|R\rangle$ corresponds to the $84P_{3/2}$ Rydberg level \cite{Gerginov2006,Rafac1997}.

When atoms 1 and 2 are in the state $|1\rangle$, the laser $\Omega_1$ couples them to the state $|R\rangle$, and the laser $\Omega_A$ couples them to the state $|A\rangle$. For the target atom (atom 3), the transitions from $|0\rangle$ and $|1\rangle$ to $|R\rangle$ are driven by the lasers $\Omega_0$ and $\Omega_1$, while the transitions to $|A\rangle$ are driven by the lasers $\Omega_{A0}$ and $\Omega_{A1}$, respectively. Two-photon detuning is assumed for all lasers to avoid decoherence caused by single-photon resonant excitation. For the two transition pathways on the target atom, $|0\rangle \leftrightarrow |R\rangle$ and $|1\rangle \leftrightarrow |R\rangle$, we set $\Delta_0 \approx \Delta_1 \equiv \Delta_R$. This approximation is well justified because the energy gap between the states $|0\rangle$ and $|1\rangle$ is much smaller than the single-photon detuning of the Rydberg state; therefore, the detuning difference between the two pathways can be neglected. In practice, the hyperfine splitting of the ground state in Rydberg atomic experiments is typically on the order of hundreds of MHz to several GHz, while the detuning $\Delta_R$ is generally taken to be tens of GHz \cite{millman1940radiofrequency, essen1961hyperfine}. Furthermore, the detuning of the auxiliary level $|A\rangle$ for all atoms is set as $-\Delta_A$. Moreover, the frequencies of the laser fields can be chosen independently for the control and target atoms, taking into account the difference in their energy level structures, ensuring that the Rabi frequencies and detunings can be adjusted separately. The interatomic distances are denoted by $r_{ij}$ ($i,j=1,2,3$), and the interaction strengths are controlled by adjusting these distances \cite{walker2008dipole, olaya2020c6}. In the following context, we assume that the three atoms form an equilateral triangle with $r_{ij}\equiv r$, so that $V_{ij}\equiv V$.
	
The Hamiltonian of the system is given by
\begin{equation}
\hat{H}_{\mathrm{full}} = \hat{H}_{1} \otimes \hat{I}_{2} \otimes \hat{I}_{3} + \hat{I}_{1} \otimes \hat{H}_{2} \otimes \hat{I}_{3} + \hat{I}_{1} \otimes \hat{I}_{2} \otimes \hat{H}_{3} + \hat{H}_v, \label{eq:full_hamiltonian}
\end{equation}
where $\hat{I}_j$ is the identity operator for atom $j$, and the single-atom Hamiltonian for atom $j$ ($j=1,2,3$) is given by
\begin{align}
\hat{H}_{1} &= \frac{\Omega_{1}}{2} e^{i\Delta_R t} \ket{1}_1\bra{R} + \frac{\Omega_{A1}}{2} e^{i\Delta_A t} \ket{1}_1\bra{A} + \mathrm{H.c.}, \\ 
\hat{H}_{2} &= \frac{\Omega_{1}}{2} e^{i\Delta_R t} \ket{1}_2\bra{R} + \frac{\Omega_{A1}}{2} e^{i\Delta_A t} \ket{1}_2\bra{A} + \mathrm{H.c.}, \\ 
\hat{H}_{3} &= \frac{\Omega_{1}}{2} e^{i\Delta_R t} \ket{1}_3\bra{R} + \frac{\Omega_{0}}{2} e^{i\Delta_R t} \ket{0}_3\bra{R} \notag \\
&\quad + \frac{\Omega_{A1}}{2} e^{i\Delta_A t} \ket{1}_3\bra{A} + \frac{\Omega_{A0}}{2} e^{i\Delta_A t} \ket{0}_3\bra{A} + \mathrm{H.c.}
\end{align}
The Rydberg interaction term $\hat{H}_v$ in the Hamiltonian~\eqref{eq:full_hamiltonian} is given by
\begin{equation}
\hat{H}_v = \sum_{m=1}^{2} \sum_{n=2}^{3} V_{mn} \ket{RR}_{mn}\bra{RR}  ~~~(m<n).
\end{equation}

To obtain the effective Hamiltonian in the computational basis $\{\ket{000}, \ket{001}, \ket{010},$ $\ket{011}, \ket{100}, \ket{101}, \ket{110}, \ket{111}\}$,  we apply two unitary transformations to the Hamiltonian~\eqref{eq:full_hamiltonian}. First, we choose the transformation operator $\hat{U}_1(t) = e^{-i(\hat{H}_v + \hat{H}_0)t}$, where $\hat{H}_0 = \Delta_R ( \ket{0RR}\bra{0RR} + \ket{R0R}\bra{R0R} + \ket{RR0}\bra{RR0} + \ket{R1R}\bra{R1R} + \ket{1RR}\bra{1RR} + \ket{RR1}\bra{RR1} )$. The transformation shifts the Hamiltonian from the Schr\"odinger picture to the interaction one and eliminates the time-dependent fast-oscillating phases under the condition $V=\Delta_R$ related to the Rydberg anti-blockade effect. On this basis, a second transformation $\hat{U}_2(t) = e^{-i\hat{H}_0 t}$ is applied, rendering all transition terms involving the single- and double-excitation states as high-frequency oscillatory terms. These rapidly varying terms are then neglected under the rotating-wave approximation, thereby eliminating the degrees of freedom of the intermediate excited states; see the Appendix for the detailed derivation. After these unitary transformations and the high-frequency approximation, the high-excitation degrees of freedom are effectively eliminated, yielding the following effective Hamiltonian $\hat{H}_{\mathrm{eff}}$ defined solely in the computational basis:
\begin{widetext}
\begin{align}
\hat{H}_{\mathrm{eff}} =& \frac{\Omega_0^2}{4\Delta_R} \ket{000}\bra{000} + \frac{\Omega_1^2}{4\Delta_R} \ket{001}\bra{001} 
+ \frac{\Omega_1^2 + \Omega_0^2}{4\Delta_R} \ket{010}\bra{010} + \frac{\Omega_1^2}{2\Delta_R} \ket{011}\bra{011} \notag \\
&+ \frac{\Omega_1^2 + \Omega_0^2}{4\Delta_R} \ket{100}\bra{100} + \frac{\Omega_1^2}{2\Delta_R} \ket{101}\bra{101}+ \frac{2\Omega_1^2 + \Omega_0^2}{4\Delta_R} \ket{110}\bra{110} + \frac{3\Omega_1^2}{4\Delta_R} \ket{111}\bra{111} \notag \\
&+ \frac{3\Omega_1^2 + \Omega_0^2}{4\Delta_R} \ket{RRR}\bra{RRR} + \frac{3\Omega_1^3}{4\Delta_R^2} \left( \ket{111}\bra{RRR} + \mathrm{H.c.} \right) 
+ \frac{3\Omega_1^2\Omega_0}{4\Delta_R^2} \left( \ket{110}\bra{RRR} + \mathrm{H.c.} \right).\label{eq:eff_hamiltonian}
\end{align}
\end{widetext}

\section{III. Schemes of three-qubit quantum gates with high-fidelity by incorporating the intermediate state $\ket{A}$}
The effective Hamiltonian in Eq.~\eqref{eq:eff_hamiltonian} contains Stark shift terms in diagonal entries, which introduce additional dynamical phases and compromise the accuracy of gate operations. To achieve high-fidelity quantum gates, these Stark shifts must be eliminated. For the ground states, it follows from Eq.~\eqref{eq:eff_hamiltonian} that $\ket{000}$, $\ket{001}$, $\ket{010}$, $\ket{011}$, $\ket{100}$, $\ket{101}$, $\ket{110}$, and $\ket{111}$ all acquire the corresponding Stark shift terms. An intermediate state $\ket{A}$ is introduced to eliminate these shifts. Through similar unitary transformations and the rotating-wave approximation, the effective Hamiltonian generated by the state $\ket{A}$ can be obtained. Under appropriate parameter matching conditions, the ground-state Stark shifts in Eq.~\eqref{eq:eff_hamiltonian} are exactly canceled by the contributions from the state $\ket{A}$.
	
For the triple-excitation state $\ket{RRR}$, its Stark shift must be eliminated by modifying the Rydberg antiblockade condition. In the triple-excitation process, the effective detuning is $3(\Delta_R-V)$, which yields the resonance condition $V = \Delta_R$. However, $\ket{RRR}$ still retains a residual Stark shift term $(3\Omega_1^2 + \Omega_0^2)/(4\Delta_R) \ket{RRR}\bra{RRR}$, which disrupts the resonance. To address this, $V$ is reduced by $\delta V$, lowering the energy of the triple-excitation state by $3\delta V$. Setting $3\delta V = (3\Omega_1^2 + \Omega_0^2)/(4\Delta_R)$, we obtain $\delta V = (3\Omega_1^2 + \Omega_0^2)/(12\Delta_R)$, and the corrected Rydberg antiblockade condition is $V = \Delta_R -\delta V $.  Under this condition, the Stark shifts of both the ground state and the triple-excitation state are eliminated, and the system's dynamics are described by a pure coupling Hamiltonian. For different types of the quantum gates, such as the Toffoli, CCZ, and CCH gates, the auxiliary laser configurations need to be adjusted accordingly, as analyzed below.

\subsection{A. Construction of the Toffoli gate}
For the Toffoli gate, we set $\Omega_0 = \Omega_1$ and $\Omega_{A0} = \Omega_{A1} \equiv \Omega_A$. In this case, the effective Hamiltonian generated by the state $\ket{A}$ is given by
\begin{widetext}
\begin{align}
\hat{H}_{T}^{\mathrm{(A)}} = &-\frac{\Omega_A^2}{4\Delta_A} \Big( \ket{000}\bra{000} + \ket{001}\bra{001} \Big) 
- \frac{3\Omega_A^2}{4\Delta_A} \Big( \ket{110}\bra{110} + \ket{111}\bra{111} \Big) \notag \\
& - \frac{\Omega_A^2}{2\Delta_A} \Big( \ket{010}\bra{010} + \ket{011}\bra{011} + \ket{100}\bra{100} + \ket{101}\bra{101} \Big). \label{eq:eff_hamiltonian_Toffli}
\end{align}
\end{widetext}
When the parameter matching condition $\Omega_1^2/\Delta_R = \Omega_A^2/\Delta_A$ is satisfied, the Stark shifts of the ground states in $\hat{H}_{\mathrm{eff}}$ can be counteracted by those in $\hat{H}_{T}^{\mathrm{(A)}}$. Together with the modified Rydberg anti-blockade condition $V = \Delta_R - \Omega_1^2/(3\Delta_R)$, the residual Stark shift of the $\ket{RRR}$ state is eliminated, and the Hamiltonian~\eqref{eq:eff_hamiltonian} is reduced to
\begin{equation}
\hat{H}_{\mathrm{T}}^{\mathrm{(eff)}} = \frac{3\Omega_1^3}{4\Delta_R^2} \left( \ket{110}\bra{RRR} + \ket{111}\bra{RRR} + \mathrm{H.c.} \right)\label{eq:eff_hamiltonian1},
\end{equation}
In the subspace $\{\ket{110}, \ket{111}, \ket{RRR}\}$, the effective Hamiltonian $\hat{H}_{\mathrm{T}}^{\mathrm{(eff)}}$ can be expressed as
\begin{equation}
\hat{H}_{\mathrm{T}}^{\mathrm{(eff)}} = 
\begin{pmatrix}
0 & 0 & g \\
0 & 0 & g \\
g & g & 0
\end{pmatrix}, \quad g = \frac{3\Omega_1^3}{4\Delta_R^2}.
\end{equation}

The evolution operator of this Hamiltonian is $U(t) = e^{-i\hat{H}_{\mathrm{T}}^{\mathrm{(eff)}} t}$, which yields
\begin{widetext}
\begin{equation}
U(t) = \begin{pmatrix}
\dfrac{1+\cos(\sqrt{2}gt)}{2} & \dfrac{-1+\cos(\sqrt{2}gt)}{2} & -\dfrac{i}{\sqrt{2}}\sin(\sqrt{2}gt) \\
\dfrac{-1+\cos(\sqrt{2}gt)}{2} & \dfrac{1+\cos(\sqrt{2}gt)}{2} & -\dfrac{i}{\sqrt{2}}\sin(\sqrt{2}gt) \\
-\dfrac{i}{\sqrt{2}}\sin(\sqrt{2}gt) & -\dfrac{i}{\sqrt{2}}\sin(\sqrt{2}gt) & \cos(\sqrt{2}gt)
\end{pmatrix}.
\end{equation}
\end{widetext}
When $t_g = \dfrac{\pi}{\sqrt{2}g} = \dfrac{2\sqrt{2}\pi\Delta_R^2}{3\Omega_1^3}$, we have $\cos(\sqrt{2}gt_g) = -1$ and $\sin(\sqrt{2}gt_g) = 0$. The evolution operator then becomes
\begin{equation}
U(t_g) = \begin{pmatrix}
		    0 & -1 & 0 \\
			-1 & 0 & 0 \\
			0 & 0 & -1
		   \end{pmatrix}.
\end{equation}
In the subspace $\{\ket{110}, \ket{111}\}$, $U(t_g)$ gives the exchange between the states $\ket{110}$ and $\ket{111}$. After implementing a local operation of $\pi$ phase shift for $U(t_g)$, the Toffoli gate in the computational basis can be obtained.
	
\subsection{B. Construction of the CCZ gate}
For the CCZ gate, we set $\Omega_0 = 0$, $\Omega_{A1} = \Omega_A$, and $\Omega_{A0} = 0$. In this case, the effective Hamiltonian generated by the state $\ket{A}$ is given by
\begin{widetext}
\begin{align}
	\hat{H}_{\mathrm{CCZ}}^{\mathrm{(A)}} = &-\frac{\Omega_A^2}{4\Delta_A} \left( \ket{001}\bra{001} + \ket{010}\bra{010} + \ket{100}\bra{100} \right) \notag \\
	& - \frac{\Omega_A^2}{2\Delta_A} \left( \ket{011}\bra{011} + \ket{101}\bra{101} + \ket{110}\bra{110} \right)
	- \frac{3\Omega_A^2}{4\Delta_A} \ket{111}\bra{111}.\label{eq:eff_hamiltonian_CCZ}
\end{align}
\end{widetext}
When the parameter matching condition $\Omega_1^2/\Delta_R = \Omega_A^2/\Delta_A$ is satisfied, the Stark shifts of the ground states in $\hat{H}_{\mathrm{eff}}$ can be counteracted by those in $\hat{H}_{\mathrm{CCZ}}^{\mathrm{(A)}}$. Together with the modified Rydberg anti-blockade condition $V = \Delta_R - \Omega_1^2/(4\Delta_R)$, the residual Stark shift of the state $\ket{RRR}$ is eliminated, and the Hamiltonian~\eqref{eq:eff_hamiltonian} is reduced to
\begin{equation}
\hat{H}_{\mathrm{CCZ}}^{\mathrm{(eff)}} = \frac{3\Omega_1^3}{4\Delta_R^2} \left( \ket{111}\bra{RRR} + \mathrm{H.c.} \right) \label{eq:eff_hamiltonian2}.
\end{equation}
In the subspace $\{\ket{111}, \ket{RRR}\}$, the effective Hamiltonian $\hat{H}_{\mathrm{CCZ}}^{\mathrm{(eff)}}$ can be expressed as
\begin{equation}
		\hat{H}_{\mathrm{CCZ}}^{\mathrm{(eff)}} = 
		\begin{pmatrix}
			0 & g \\
			g & 0
		\end{pmatrix}, \quad g = \frac{3\Omega_1^3}{4\Delta_R^2}.
	\end{equation}

The evolution operator of this Hamiltonian is $U(t) = e^{-i\hat{H}_{\mathrm{CCZ}}^{\mathrm{(eff)}} t}$, which in the subspace $\{\ket{111}, \ket{RRR}\}$ is given by
	\begin{equation}
		U(t) = 
		\begin{pmatrix}
			\cos(gt) & -i\sin(gt) \\
			-i\sin(gt) & \cos(gt)
		\end{pmatrix}.
	\end{equation}
When $t_g = \dfrac{\pi}{g} = \dfrac{4\pi\Delta_R^2}{3\Omega_1^3}$, we have $\cos(gt_g) = -1$ and $\sin(gt_g) = 0$. The evolution operator then becomes
	\begin{equation}
		U(t_g) = 
		\begin{pmatrix}
			-1 & 0 \\
			0 & -1
		\end{pmatrix}.
	\end{equation}
A $\pi$ phase is obtained to the state $\ket{111}$, while the other computational basis remain unchanged, thereby implementing the operation of the CCZ gate.

\subsection{C. Construction of the CCH gate}
For the CCH gate, we set $\Omega_0 = \Omega_1 / \tan(\pi/8)$ and define $\xi = \Omega_0/\Omega_1 = \cot(\pi/8) = \sqrt{2}+1$. In this case, the effective Hamiltonian generated by the state $\ket{A}$  is given by
\begin{widetext}
\begin{align}
	\hat{H}_{\mathrm{CCH}}^{\mathrm{(A)}} = &-\frac{\Omega_{A0}^2}{4\Delta_A} \ket{000}\bra{000} - \frac{\Omega_{A1}^2}{4\Delta_A} \ket{001}\bra{001}
	- \frac{\Omega_{A1}^2 + \Omega_{A0}^2}{4\Delta_A} \ket{010}\bra{010}
	- \frac{\Omega_{A1}^2}{2\Delta_A} \ket{011}\bra{011} \notag \\
	& - \frac{\Omega_{A1}^2 + \Omega_{A0}^2}{4\Delta_A} \ket{100}\bra{100}
	- \frac{\Omega_{A1}^2}{2\Delta_A} \ket{101}\bra{101}
	- \frac{2\Omega_{A1}^2 + \Omega_{A0}^2}{4\Delta_A} \ket{110}\bra{110}
	- \frac{3\Omega_{A1}^2}{4\Delta_A} \ket{111}\bra{111}.\label{eq:eff_hamiltonian_CCH}
\end{align}
\end{widetext}
When the parameter matching conditions $\Omega_{A1}^2/\Delta_A = \Omega_1^2/\Delta_R$ and $\Omega_{A0}^2/\Delta_A = \Omega_0^2/\Delta_R$ are satisfied, the Stark shifts of the ground states in $\hat{H}_{\mathrm{eff}}$ can be counteracted by those in $\hat{H}_{\mathrm{CCH}}^{\mathrm{(A)}}$. Together with the modified Rydberg antiblockade condition $V = \Delta_R - \frac{3\Omega_1^2 + \Omega_0^2}{12\Delta_R}$, the residual Stark shift of the state $\ket{RRR}$ is eliminated, and the Hamiltonian~\eqref{eq:eff_hamiltonian} is reduced to
\begin{equation}
\hat{H}_{\mathrm{CCH}}^{\mathrm{(eff)}} = \frac{3\Omega_1^3}{4\Delta_R^2} \left( \ket{111}\bra{RRR} + \xi\ket{110}\bra{RRR} + \mathrm{H.c.} \right) \label{eq:eff_hamiltonian3}.
\end{equation}
In the subspace $\{\ket{110}, \ket{111}, \ket{RRR}\}$, the effective Hamiltonian $\hat{H}_{\mathrm{CCH}}^{\mathrm{(eff)}}$ can be expressed as
\begin{equation}
		\hat{H}_{\mathrm{CCH}}^{\mathrm{(eff)}} = 
		\begin{pmatrix}
			0 & 0 & \xi g \\
			0 & 0 & g \\
			\xi g & g & 0
		\end{pmatrix}, \quad g = \frac{3\Omega_1^3}{4\Delta_R^2}.
\end{equation}

The evolution operator of this Hamiltonian is $U(t) = e^{-i\hat{H}_{\mathrm{CCH}}^{\mathrm{(eff)}} t}$, whose matrix form is given by
\begin{widetext}
	\begin{equation}
		U(t) = 
		\begin{pmatrix}
			\dfrac{1+\xi^2\cos(\sqrt{1+\xi^2}gt)}{1+\xi^2} & \dfrac{\xi(\cos(\sqrt{1+\xi^2}gt)-1)}{1+\xi^2} & -\dfrac{i\xi\sin(\sqrt{1+\xi^2}gt)}{\sqrt{1+\xi^2}} \\
			\dfrac{\xi(\cos(\sqrt{1+\xi^2}gt)-1)}{1+\xi^2} & \dfrac{\xi^2+\cos(\sqrt{1+\xi^2}gt)}{1+\xi^2} & -\dfrac{i\sin(\sqrt{1+\xi^2}gt)}{\sqrt{1+\xi^2}} \\
			-\dfrac{i\xi\sin(\sqrt{1+\xi^2}gt)}{\sqrt{1+\xi^2}} & -\dfrac{i\sin(\sqrt{1+\xi^2}gt)}{\sqrt{1+\xi^2}} & \cos(\sqrt{1+\xi^2}gt)
		\end{pmatrix}.
	\end{equation}
\end{widetext}
Taking the gate time
\begin{equation}
t_g = \frac{\pi}{\sqrt{1+\xi^2}g} = \frac{4\pi\Delta_R^2}{3\Omega_1^3\sqrt{1+\xi^2}},
\end{equation}
we have $\cos(\sqrt{1+\xi^2}gt_g) = -1$ and $\sin(\sqrt{1+\xi^2}gt_g) = 0$. Substituting $\xi = \sqrt{2}+1$, we obtain
\begin{equation}
U(t_g) = 
\begin{pmatrix}
		-\dfrac{1}{\sqrt{2}} & -\dfrac{1}{\sqrt{2}} & 0 \\
		-\dfrac{1}{\sqrt{2}} & \dfrac{1}{\sqrt{2}} & 0 \\
		0 & 0 & -1
\end{pmatrix}.
\end{equation}
After implementing a local operation of $\pi$ phase shift, this matrix acts on the subspace $\{\ket{110}, \ket{111}\}$  as follows:
\[
\ket{110} \rightarrow \frac{1}{\sqrt{2}}(\ket{110} + \ket{111}), \quad
\ket{111} \rightarrow \frac{1}{\sqrt{2}}(\ket{110} - \ket{111}),
\]
which is the Hadamard transform of the target qubit. Since the other computational basis remain unchanged, the operation of the CCH gate can be realized.	

Once the above three gates satisfy their respective parameter matching conditions and Rydberg anti-blockade conditions at the operation time $t_g$, the evolution operator can implement the corresponding three-qubit quantum gate operations on the computational basis $\{\ket{000}$, $\ket{001}$, $\ket{010}$, $\ket{011}$, $\ket{100}$, $\ket{101}$, $\ket{110}$, $\ket{111}\}$.
	
\section{IV. Numerical results and fidelity analysis}
\subsection{A. Calculation of the fidelity of the quantum gates}
To evaluate the feasibility of the proposed three-qubit quantum gate schemes under the realistic experimental conditions, we employ the Lindblad master equation to describe the dynamical evolution of the system in a dissipative environment:
\begin{equation}
\frac{d\hat{\rho}}{dt} = -i[\hat{H},\hat{\rho}] + \sum_{\mu} \left( 2\hat{L}_{\mu}\hat{\rho}\hat{L}_{\mu}^{\dagger} - \{\hat{L}_{\mu}^{\dagger}\hat{L}_{\mu},\hat{\rho}\} \right).
\label{eq:master}
\end{equation}
Here, $\hat{H}$ is the effective Hamiltonian of the corresponding quantum gates, and $\hat{L}_{\mu}$ denotes the Lindblad jump operator for each dissipative channel. In this scheme, the dissipative processes include the spontaneous emission from the Rydberg state $|R\rangle$ and the auxiliary state $|A\rangle$, with decay rates set to $\gamma_R = 2\pi \times 1\ \text{kHz}$ and $\gamma_A = 2\pi \times 2\ \text{MHz}$, respectively \cite{bai2020magic}. For each atom, both the Rydberg and auxiliary states can decay to the two ground states $|0\rangle$ and $|1\rangle$, with the corresponding jump operators given by $\hat{L}_{j}^{(R,0)} = \sqrt{\gamma_R/2}\, |0\rangle_j\langle R|$, $\hat{L}_{j}^{(R,1)} = \sqrt{\gamma_R/2}\, |1\rangle_j\langle R|$, $\hat{L}_{j}^{(A,0)} = \sqrt{\gamma_A/2}\, |0\rangle_j\langle A|$, and $\hat{L}_{j}^{(A,1)} = \sqrt{\gamma_A/2}\, |1\rangle_j\langle A|$, where $j = 1, 2, 3$.
	
\begin{figure}[!ht]
\centering
\includegraphics[width=0.34\textwidth]{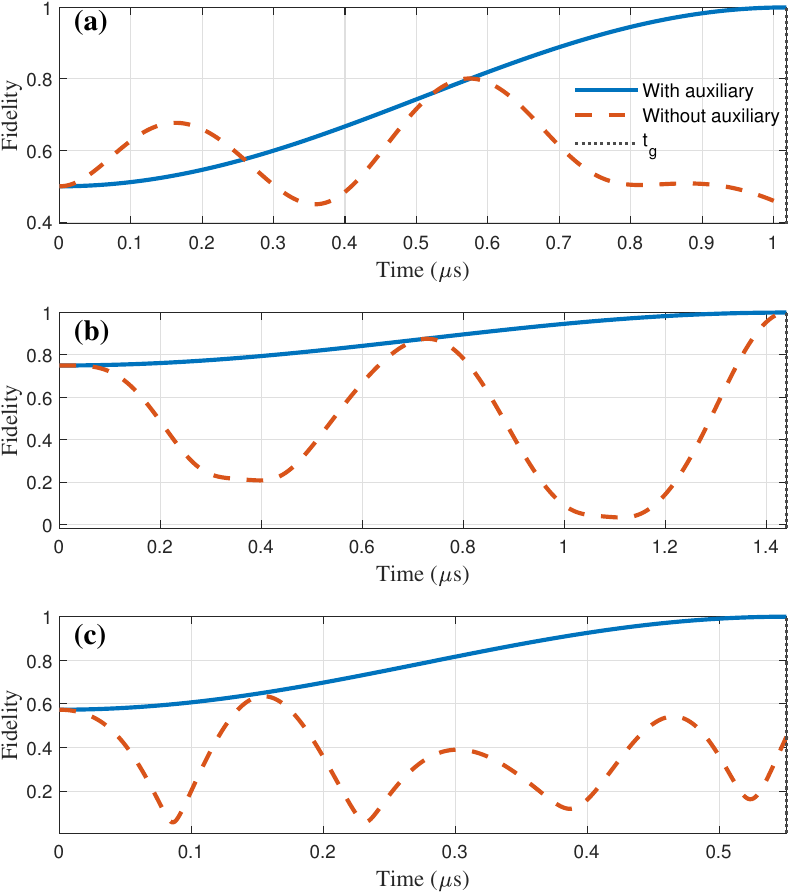}
\caption{Change of the fidelity with time for the Toffoli, CCZ, and CCH gates: comparison between schemes with and without the auxiliary level. (a) The Toffoli gate with the gate time $t_g = 1.018\ \mu$s; (b) The CCZ gate with the gate time $t_g = 1.440\ \mu$s; (c) The CCH gate with the gate time $t_g = 0.551\ \mu$s. The modified Rydberg antiblockage condition is $V = \Delta_R - (3\Omega_1^2 + \Omega_0^2)/(12\Delta_R)$. The parameters are $\Omega_1=2\pi \times200/3$~MHz, $\Omega_0 = \Omega_1/\tan(\pi/8)$, $\Omega_A = 3.25\Omega_1$, $\Omega_{A0} = \Omega_A/\tan(\pi/8)$, $\Omega_{A1} = \Omega_A$, $\Delta_R = 12\Omega_1$, and $\Delta_A$ satisfies the matching condition. The decay rates are $\gamma_R = 2\pi \times 1$~kHz for the Rydberg state and $\gamma_A = 2\pi \times 2$~MHz for the auxiliary state. }
\label{fig:three_gates_fidelity}
\end{figure}

To measure the quality of the gate operation, the fidelity is defined as
\begin{equation}
F=\langle \psi_{\mathrm{ideal}} | \hat{\rho}(t_g) | \psi_{\mathrm{ideal}} \rangle.
\label{eq:fidelity}
\end{equation}
Here, $|\psi_{\mathrm{ideal}}\rangle$ is the target state and $\hat{\rho}(t_g)$ is the actual density matrix obtained after the dissipative evolution. If the initial state is set as $\ket{\psi_0}$$=$ $a_{1}\ket{000}$ $+a_{2}\ket{001}+$$a_{3}\ket{010}$$+ $$a_{4}\ket{011}+a_{5}\ket{100}+a_{6}\ket{101} + a_{7}\ket{110}+$ $a_{8}\ket{111}$, the target states will be $\ket{\psi_{ideal}}$$=$ $a_{1}\ket{000}$ $+a_{2}\ket{001}+$$a_{3}\ket{010}$$+ $$a_{4}\ket{011}+a_{5}\ket{100}+a_{6}\ket{101}+a_{8}\ket{110}$ $+a_{7}\ket{111}$ for the Toffoli gate, $a_{1}\ket{000}$ $+a_{2}\ket{001}+$$a_{3}\ket{010}$$+ $$a_{4}\ket{011}+a_{5}\ket{100}+a_{6}\ket{101} + a_{7}\ket{110}$ $-a_{8}\ket{111}$ for the CCZ gate and $a_{1}\ket{000}$$+a_{2}\ket{001}+$$a_{3}\ket{010}$$+$$a_{4}\ket{011}$$+a_{5}\ket{100}$$+a_{6}\ket{101}+$ $1/\sqrt{2}(a_{7}+a_{8})\ket{110}$ $+1/\sqrt{2}(a_{7}-a_{8})\ket{111}$ for the CCH gate, where $a_{q}$ $(q=1,...,8)$ denote the probability amplitudes for the states. On this basis, we analyze the parameter robustness of the three quantum gates and their tolerance to errors in the Rydberg interaction. Fig.~\ref{fig:three_gates_fidelity} shows the  evolution of the fidelities for the Toffoli, CCZ, and CCH gates under two scenarios: with and without the auxiliary level. The calculation employs an equally weighted superposition state as the initial state $\ket{\psi_0}$, where all probability amplitudes $a_{q}$ are $1/\sqrt{8}$.
	
As shown in Fig.~\ref{fig:three_gates_fidelity}, after introducing the auxiliary level, the fidelities of all three gates exceed $0.999$ at their respective gate times. Specifically, Fig.~\ref{fig:three_gates_fidelity}(a) shows that the Toffoli gate achieves a fidelity of $0.9996$ at $t_g = 1.018~\mu$s with the auxiliary level, whereas the fidelity without the auxiliary level is only $0.4448$ at the same time. Fig.~\ref{fig:three_gates_fidelity}(b) shows that the CCZ gate achieves a fidelity of $0.9997$ at $t_g = 1.440~\mu$s with the auxiliary level, while the fidelity without the auxiliary level is also $0.9997$, with virtually no difference between the two. This is because the CCZ gate involves only single-channel coupling via $|111\rangle$, and the Stark shift contributes only a global phase, which does not affect the fidelity. Fig.~\ref{fig:three_gates_fidelity}(c) shows that the CCH gate with the auxiliary level reaches a fidelity of $0.9998$ at $t_g = 0.551~\mu$s, whereas the scheme without the auxiliary level achieves only $0.4491$ at the same time.
	
A common feature in Fig.~\ref{fig:three_gates_fidelity}(a)-\ref{fig:three_gates_fidelity}(c) is that the fidelity curves for the scheme with the auxiliary level rise more smoothly, while those without the auxiliary level exhibit dramatic oscillations due to the coherent dynamics caused by the effective detuning arising from the Stark shifts. The results indicate that the auxiliary level enhances the effective coupling strength and improves system coherence by eliminating the Stark shifts. Without the auxiliary level, it is highly challenging to achieve the same fidelity, a fact that validates the universality and effectiveness of our scheme for different types of three-qubit quantum gates.	 
\begin{figure}[!ht]
\centering
\includegraphics[width=0.40\textwidth]{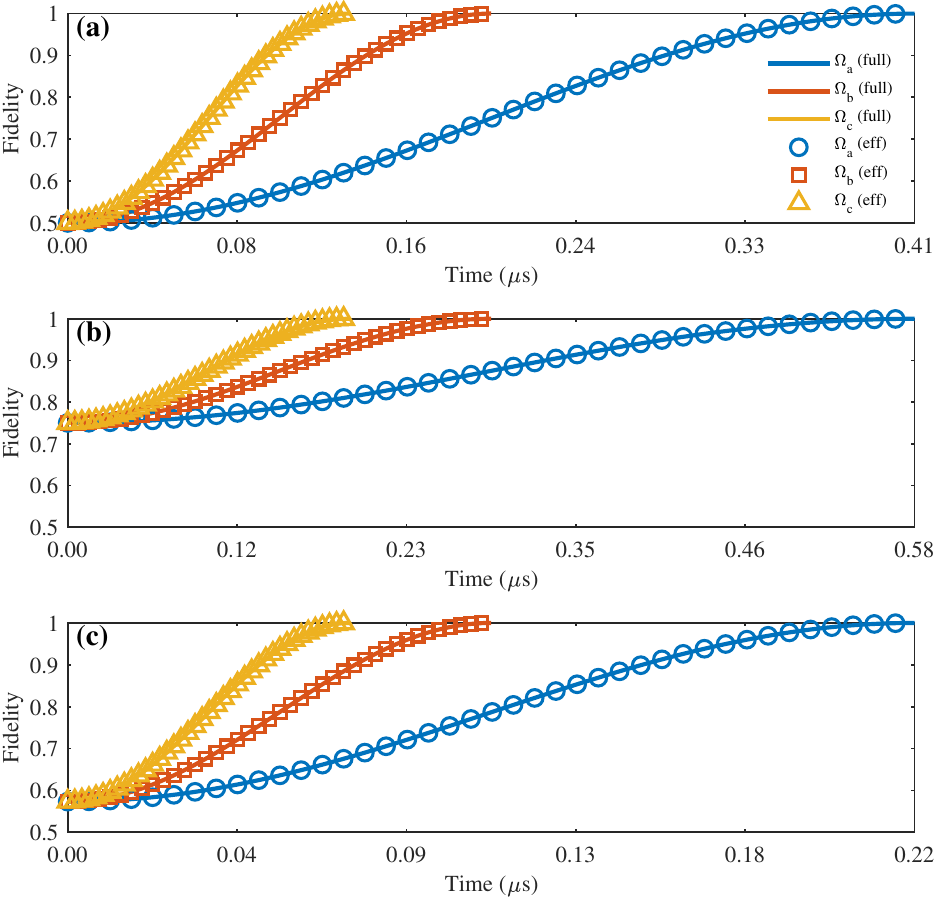}
\caption{Change of the fidelity with time under different Rabi frequencies $\Omega_1$ for the three quantum gates: (a) The Toffoli gate; (b) The CCZ gate; (c) The CCH gate. The solid lines denote the results obtained with the full Hamiltonian, while the open markers denote those obtained with the effective Hamiltonian. The three curves correspond to $\Omega_a =2\pi \times166.7$ MHz, $\Omega_b =2\pi \times333.3$ MHz, and $\Omega_c =2\pi \times500.0$ MHz, respectively. The other parameters are the same as in Fig.~\ref{fig:three_gates_fidelity}.}
\label{fig:three_gates_Omega}
\end{figure}
	
\subsection{B. Effect of different Rabi frequencies on the fidelity of the quantum gates}
To investigate the dependence of the quantum gate's performance on the external driving, we examined the effect of different Rabi frequencies $\Omega_1$ on the fidelity of the quantum gates. 
Fig.~\ref{fig:three_gates_Omega} shows the change of the fidelity with time $t$ for three different gates with different values of driving $\Omega_1$ ($\Omega_a=2\pi \times166.7$ MHz, $\Omega_b=2\pi \times333.3$ MHz and $\Omega_c=2\pi \times500.0$ MHz). We chose the same initial state as in Fig.~\ref{fig:three_gates_fidelity} for the calculation. It can be seen from Figs.~\ref{fig:three_gates_Omega}(a)-\ref{fig:three_gates_Omega}(c) that the results obtained from the full Hamiltonian in Eq.~\eqref{eq:full_hamiltonian} and those obtained from the effective Hamiltonians in Eqs.~\eqref{eq:eff_hamiltonian1}, \eqref{eq:eff_hamiltonian2} and \eqref{eq:eff_hamiltonian3} are in excellent agreement, which validates the scheme. For other initial states, the difference in the final-state fidelity is very small. Although the fidelity at intermediate times may vary depending on the choice of the initial state, the consistency between the effective Hamiltonian and the full Hamiltonian holds universally. Increasing $\Omega_1$ significantly reduces the gate operation times for all the three gates. Among them, the CCH gate has a shorter operation time than the other two gates at all driving strengths, which is attributed to the different effective coupling strengths of the three gates. These results indicate that, under dissipation-free conditions, the present scheme enables fast, high-fidelity three-qubit quantum gates. 

\begin{figure}[!ht]
\centering
\includegraphics[width=0.49\textwidth]{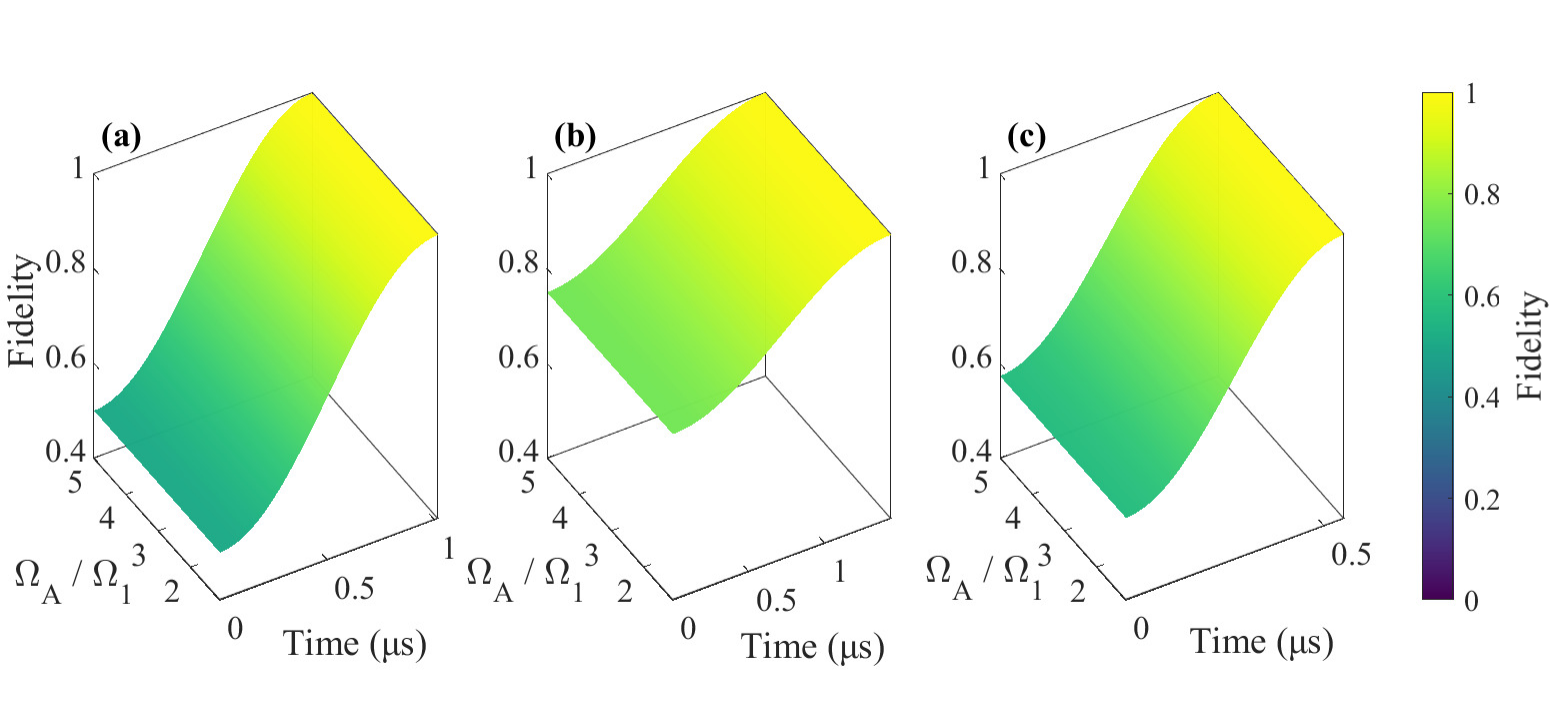}
\caption{Fidelity of the three quantum gates as a function of the evolution time and the Rabi frequency ratio $\Omega_A/\Omega_1$. (a) The Toffoli gate; (b) The CCZ gate; (c) The CCH gate. The other parameters are the same as in Fig.~\ref{fig:three_gates_fidelity}.}
\label{fig:three_gates_3d}
\end{figure}
	
We calculated the change of the fidelity with time for different values of $\Omega_A/\Omega_1$ in order to investigate the effect of the auxiliary laser on the performance of the three gates. As shown in Fig.~\ref{fig:three_gates_3d}, provided that both the parameter matching conditions and the modified Rydberg antiblockade conditions are satisfied, the fidelity for the three gates remain nearly unchanged with varying $\Omega_A/\Omega_1$. As shown in Figs.~\ref{fig:three_gates_3d}(a)-\ref{fig:three_gates_3d}(c), it indicates that all three gates exhibit good robustness with respect to this parameter, and the scheme does not depend on the specific value of $\Omega_A/\Omega_1$.
\begin{figure}[!ht]
\centering
\includegraphics[width=0.49\textwidth]{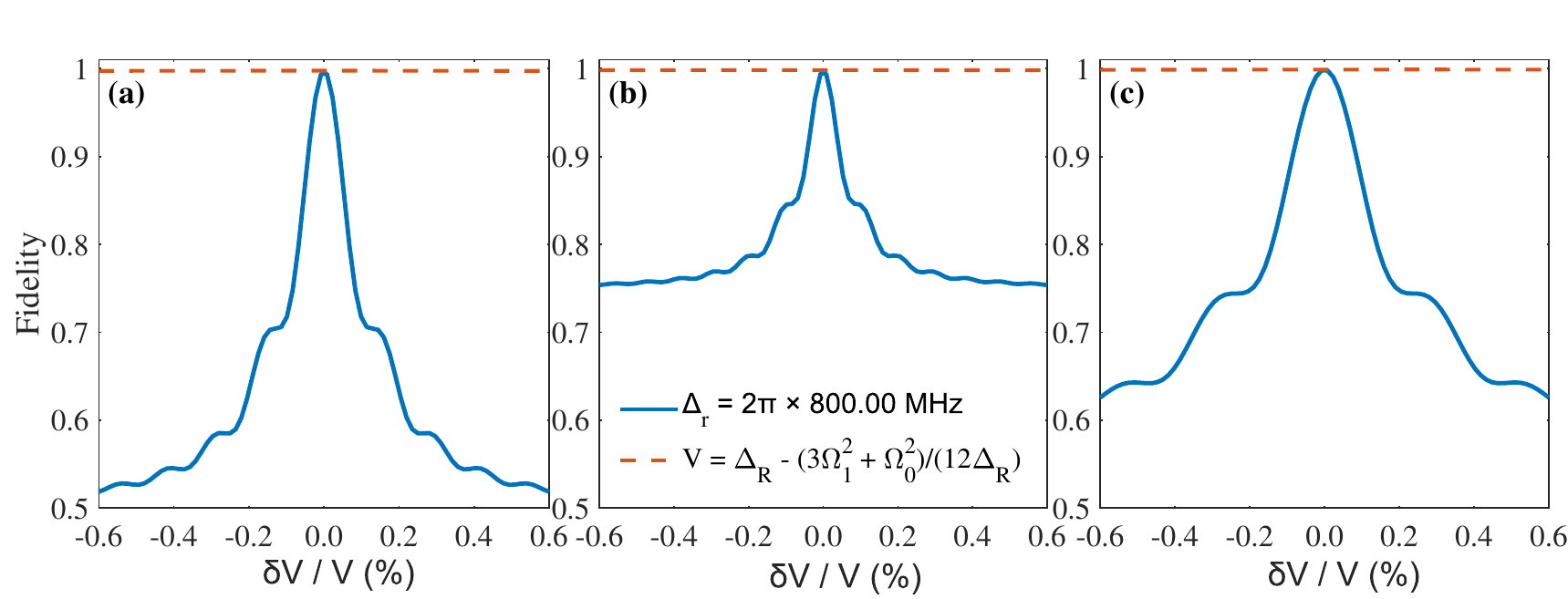}
\caption{Fidelity of the three quantum gates as a function of the relative fluctuation $\delta V / V$ of the Rydberg interaction. (a) The Toffoli gate; (b) The CCZ gate; (c) The CCH gate. The solid blue lines correspond to a fixed detuning $\Delta_R$, while the dashed orange lines correspond to dynamically adjusting $\Delta_R$ according to the modified Rydberg antiblockade condition $V = \Delta_R - (3\Omega_1^2 + \Omega_0^2)/(12\Delta_R)$. The system parameters are $\Omega_1=2\pi \times200/3$~MHz, $\Delta_R = 12\Omega_1$, and $\Omega_A = 3.25\Omega_1$. The calculations include all the dissipative decays and use the uniform superposition states as the initial states.}
\label{fig:three_gates_deltaV}
\end{figure}
	
\subsection{C. Tolerance of the three-qubit quantum gates to the fluctuations of the Rydberg interaction}
To evaluate the tolerance of the three gates to the fluctuations of the Rydberg interaction, we calculated the fidelity as a function of the relative fluctuation $\delta V /V$, as shown in Fig.~\ref{fig:three_gates_deltaV}. Fig.~\ref{fig:three_gates_deltaV}(a)-\ref{fig:three_gates_deltaV}(c) display the fidelity curves versus the relative fluctuation $\delta V/V$ for the three gates. When $\Delta_R$ is fixed, the fidelity of all three gates decreases symmetrically with increasing $\left| \delta V / V \right|$, indicating strong sensitivity to the fluctuation of the Rydberg interaction. In contrast, when the detuning $\Delta_R$ is dynamically adjusted to satisfy the modified Rydberg antiblockade condition, the fidelity of all three gates remains close to unity throughout the parameter range and is nearly unaffected by $\left|\delta V/V\right|$. These results demonstrate that the modified Rydberg antiblockade condition effectively compensates for parameter fluctuations, thereby rendering all three schemes highly robust to such variations. They also confirm that by adjusting $\Delta_R$ to match the actual interaction strength one can precisely cancel the Stark shift, thereby ensuring high-fidelity operation and providing theoretical support for experimental implementation.

\subsection{D. Effect of dissipation on the fidelity of the three-qubit quantum gates}
\begin{figure}[!ht]
\centering
\includegraphics[width=0.49\textwidth]{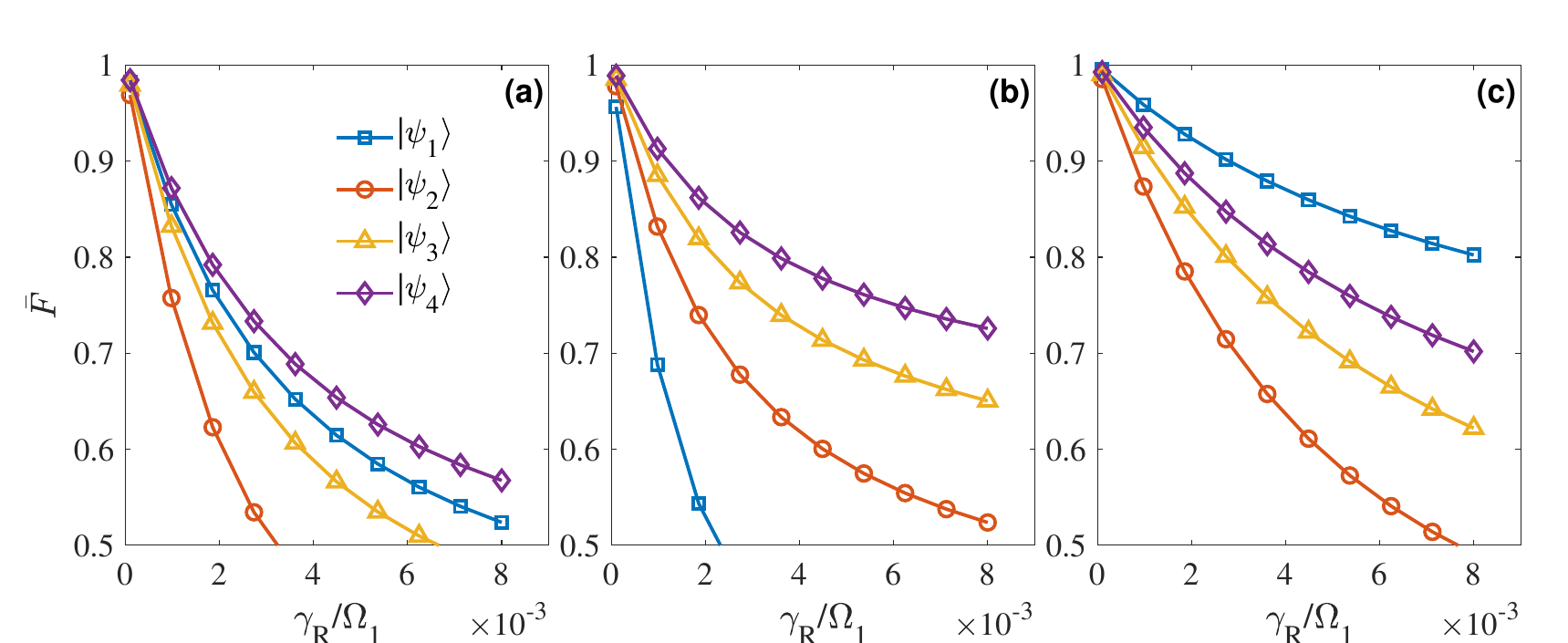}
\caption{Average fidelity of the three quantum gates as a function of $\gamma_R/\Omega_1$. (a) The Toffoli gate; (b) The CCZ gate; (c) The CCH gate. The parameters are $\Omega_1=2\pi \times200/3$~MHz, $\Delta_R = 12\Omega_1$, $\Omega_A = 3.25\Omega_1$, and $\Delta_A$ is determined by the parameter matching condition. The decay rate of the Rydberg state is $\gamma_R = 2\pi \times 1$~kHz, and that of the auxiliary state is $\gamma_A = 2\pi \times 2$~MHz. The range of $\gamma_R/\Omega_1$ is from $0$ to $8\times10^{-3}$.}
\label{fig:three_gates_gamma}
\end{figure}

To comprehensively evaluate the effect of the dissipation on the fidelity of the three gates, we integrate over the initial state $|\psi(\eta)\rangle$ for a continuous parameter $\eta$, which is used to control the weighting ratio among the different computational basis in the initial state. We further define the average fidelity as~\cite{SuSL2016, su2018one}
\begin{equation}
\overline{F} = \frac{1}{2\pi} \int_0^{2\pi} \langle \psi_{\mathrm{ideal}} | \hat{\rho}(t_g,\eta) |\psi_{\mathrm{ideal}} \rangle d\eta.
\label{eq:avg_fidelity}
\end{equation}
Four initial states are selected to calculate the average fidelity. As the parameter $\eta$ varies, the initial states change accordingly. By gradually increasing the number and complexity of the basis states involved in the superpositions of these four initial states, we cover different types of input states. To avoid drawing one-sided conclusions from measurements of only one or two initial states, we take the integral average of the fidelity with respect to $\eta$ over the interval $[0, 2\pi]$, thereby providing a more objective and comprehensive assessment of how dissipation affects the fidelity of each gate. The four initial states are chosen as follows:
$|\psi_1(\eta)\rangle = \frac{\sin\eta}{\sqrt{7}}(|000\rangle + |001\rangle + |010\rangle + |011\rangle + |100\rangle + |101\rangle + |110\rangle) + \cos\eta|111\rangle$,
$|\psi_2(\eta)\rangle = \frac{\sin\eta}{\sqrt{6}}(|000\rangle + |001\rangle + |010\rangle + |011\rangle + |100\rangle + |101\rangle) + \frac{\cos\eta}{\sqrt{2}}(|110\rangle + |111\rangle)$,
$|\psi_3(\eta)\rangle = \frac{\sin\eta}{\sqrt{5}}(|000\rangle + |001\rangle + |010\rangle + |011\rangle + |100\rangle) + \frac{\cos\eta}{\sqrt{3}}(|101\rangle + |110\rangle + |111\rangle)$,
$|\psi_4(\eta)\rangle = \frac{\sin\eta}{2}(|000\rangle + |001\rangle + |010\rangle + |011\rangle) + \frac{\cos\eta}{2}(|100\rangle + |101\rangle + |110\rangle + |111\rangle)$.
Fig.~\ref{fig:three_gates_gamma} shows the average fidelity defined by Eq.~\eqref{eq:avg_fidelity} for the three quantum gates as a function of $\gamma_R/\Omega_1$ for the four initial states. As shown in Figs.~\ref{fig:three_gates_gamma}(a)-\ref{fig:three_gates_gamma}(c), the fidelities of all three gates gradually decreases as increasing the dissipation. The dependence of the average fidelity on dissipation is affected by the choice of the initial state.  Different initial states lead to different transition probabilities from $|111\rangle$ to the other states, and thus to different fidelities. Considering the experimental decay rate of the Rydberg state, $\gamma_R = 2\pi \times 1$~kHz, which is much smaller than $\Omega_1=2\pi \times200/3$~MHz (i.e., $\gamma_R/\Omega_1 \sim 10^{-5}$), the fidelities of all three gates show no significant decline at this ratio, with those of the Toffoli, CCZ, and CCH gates being at least approximately $0.926$, $0.948$ and $0.977$, respectively. This scheme is capable of achieving high-fidelity three-qubit quantum gate operations under the experimental conditions.  

So, the experimental feasibility of the proposed three-qubit quantum gate scheme is systematically evaluated from multiple perspectives. The results by numerical simulations indicate that this scheme can achieve high-fidelity quantum gate operations within a typical range of experimental parameters and exhibits enough robustness against the fluctuations of the Rydberg interaction. It should be noted that while the introduction of the intermediate energy level $|A\rangle$ effectively eliminates the Stark shift, it also increases the experimental complexity. This is primarily reflected in the need to configure additional auxiliary lasers and perform frequency locking, as well as to precisely adjust parameters to satisfy the parameter matching conditions. Nevertheless, these additional requirements are all achievable under existing experimental conditions and lead to markedly higher gate fidelity and enhanced robustness against parameter fluctuations.

\section{V. Conclusions and discussion}
\label{sec:conclusion}
In this article, we have proposed a general theoretical framework for constructing three-qubit quantum gates based on the Rydberg antiblockade effect. By introducing an intermediate energy level $|A\rangle$ and imposing parameter matching conditions, the Stark shifts in the qubit subspace are completely canceled. Together with the modified antiblockade condition $V = \Delta_R - (3\Omega_1^2 + \Omega_0^2)/(12\Delta_R)$, the residual energy shift of the collective Rydberg state $|RRR\rangle$ is eliminated, yielding an effective Hamiltonian that contains only off-diagonal coupling terms. Within this framework, by adjusting the Rabi frequency ratio $\Omega_0/\Omega_1$ on the control and target atoms, the controlled-controlled NOT (Toffoli), controlled-controlled phase (CCZ), and controlled-controlled Hadamard (CCH) gates can be realized in the same subspace without requiring additional single-qubit compensation operations. This provides a flexible route for programmable quantum computation.

Numerical simulations show that, compared with conventional schemes without intermediate levels, our approach significantly reduces the gate operation times, with the fidelities of all three gates exceeding $0.999$ when the dissipation is not considered. Analysis based on the Lindblad master equation further demonstrates that the scheme maintains high performance within typical experimental dissipation parameter ranges. Moreover, by dynamically adjusting the detuning $\Delta_R$ to match the modified Rydberg antiblockade condition, the scheme exhibits exceptional robustness against fluctuations in the Rydberg interaction parameters. These results indicate that the scheme enables fast, high-fidelity three-qubit quantum gates within the same physical framework.

In summary, we have presented a theoretical scheme with a clear physical picture and experimental feasibility for realizing fast, high-fidelity multiqubit controlled quantum gates on neutral-atom platforms. Future work could incorporate a more comprehensive noise model to systematically evaluate the effects of laser detuning fluctuations, pulse inhomogeneities, and atomic position deviations on gate performance. In addition, the coupling scheme described here could be extended to more general multiqubit quantum circuits, thereby exploring its potential for scalable neutral-atom quantum computation and quantum information.

\begin{acknowledgments}
\textbf{Acknowledgement}: We acknowledge support from National Science Foundation of China (Grant No. 11405100) and the Natural Science Basic Research Program of Shaanxi Province (Grant No.~2026JC-YBMS-0022).
\end{acknowledgments}

\begin{appendix}
\renewcommand{\theequation}{A\arabic{equation}}
\setcounter{equation}{0}
\section*{Appendix: Derivation of $\hat{H}_{\mathrm{eff}}$ in the interaction picture}
\addcontentsline{toc}{section}{Appendix A: Detailed Derivation of $\hat{H}_{\mathrm{eff}}$ in the Interaction Picture}
	
By selecting the appropriate system parameters, the Raman transition between the Rydberg state $\ket{R}$ and the auxiliary state $\ket{A}$ is effectively suppressed. Under these conditions, the effective Hamiltonian induced by the lasers with the Rabi frequencies $\Omega_1$, $\Omega_2$, and $\Omega_A$ can be handled independently. Therefore, the Hamiltonian $\hat{H}_{full}^{(1)}(t)$ of the system in the absence of auxiliary levels can be obtained directly from Eq.~\eqref{eq:full_hamiltonian} by eliminating all terms involving $\ket{A}$; the process is not repeated here.
	
Let the transformation operator be $\hat{U}_1(t) = e^{-i(\hat{H}_v + \hat{H}_0)t}$. Under the condition $V = \Delta_R$, applying the transformation $\hat{H}_{full}^{(2)}= \hat{U}_1^\dagger(t) \hat{H}_{full}^{(1)}(t) \hat{U}_1(t) - i \hat{U}_1^\dagger(t) \dot{\hat{U}}_1(t)$ yields the effective Hamiltonian after the detailed calculation. Since the expression is rather lengthy, we divide it into the diagonal and off-diagonal parts and present them separately. The total effective Hamiltonian is $\hat{H}_{full}^{(2)} = \hat{H}_a + \hat{H}_b$. The diagonal part is
\begin{widetext}
	\begin{equation}
		\begin{aligned}
			\hat{H}_a =& \frac{\Omega_0^2}{4\Delta_R} \ket{000}\bra{000}
			+ \frac{\Omega_1^2}{4\Delta_R} \ket{001}\bra{001}
			- \frac{\Omega_1^2 + \Omega_0^2}{4\Delta_R} \ket{00R}\bra{00R}+ \frac{\Omega_1^2 + \Omega_0^2}{4\Delta_R} \ket{010}\bra{010} \\
			&			+ \frac{\Omega_1^2}{2\Delta_R} \ket{011}\bra{011}
			- \frac{2\Omega_1^2 + \Omega_0^2}{4\Delta_R} \ket{01R}\bra{01R}- \frac{\Omega_1^2 + \Omega_0^2}{4\Delta_R} \ket{0R0}\bra{0R0} \\
			&
			- \frac{\Omega_1^2}{2\Delta_R} \ket{0R1}\bra{0R1}
			+ \left(-\Delta_R + \frac{2\Omega_1^2 + \Omega_0^2}{4\Delta_R}\right) \ket{0RR}\bra{0RR}+ \frac{\Omega_1^2 + \Omega_0^2}{4\Delta_R} \ket{100}\bra{100} \\
			&
			+ \frac{\Omega_1^2}{2\Delta_R} \ket{101}\bra{101}
			- \frac{2\Omega_1^2 + \Omega_0^2}{4\Delta_R} \ket{10R}\bra{10R}+ \frac{2\Omega_1^2 + \Omega_0^2}{4\Delta_R} \ket{110}\bra{110} \\
			&
			+ \frac{3\Omega_1^2}{4\Delta_R} \ket{111}\bra{111}
			- \frac{3\Omega_1^2 + \Omega_0^2}{4\Delta_R} \ket{11R}\bra{11R}+ \left(-\Delta_R + \frac{\Omega_1^2}{2\Delta_R}\right) (\ket{RR1}\bra{RR1}+\ket{RR0}\bra{RR0}) \\
			&- \frac{2\Omega_1^2 + \Omega_0^2}{4\Delta_R} \ket{1R0}\bra{1R0}
			- \frac{3\Omega_1^2}{4\Delta_R} \ket{1R1}\bra{1R1}
			+ \left(-\Delta_R + \frac{2\Omega_1^2 + \Omega_0^2}{4\Delta_R}\right) \ket{1RR}\bra{1RR} \\
			&- \frac{\Omega_1^2 + \Omega_0^2}{4\Delta_R} \ket{R00}\bra{R00}
			- \frac{\Omega_1^2}{2\Delta_R} \ket{R01}\bra{R01}
			+ \left(-\Delta_R + \frac{2\Omega_1^2 + \Omega_0^2}{4\Delta_R}\right) \ket{R0R}\bra{R0R} \\
			&- \frac{2\Omega_1^2 + \Omega_0^2}{4\Delta_R} \ket{R10}\bra{R10}
			- \frac{3\Omega_1^2}{4\Delta_R} \ket{R11}\bra{R11}
			+ \left(-\Delta_R + \frac{2\Omega_1^2 + \Omega_0^2}{4\Delta_R}\right) \ket{R1R}\bra{R1R},
		\end{aligned}
	\end{equation}
\end{widetext}
The off-diagonal part is
\begin{widetext}
\begin{equation}
	\begin{aligned}
		\hat{H}_b =& \frac{\Omega_0 \Omega_1}{4\Delta_R} \Big( |000\rangle\langle 001| + |010\rangle\langle 011| + 2|010\rangle\langle 0RR| - 2|01R\rangle\langle 0R0| - |0R1\rangle\langle 0RR| + |100\rangle\langle 101| \\
		&+ |110\rangle\langle 111| - 2|11R\rangle\langle 1R0| - 2|11R\rangle\langle R10| + 2|100\rangle\langle R0R| - 2|10R\rangle\langle R00|- |R10\rangle\langle R11 \\
		&+ 2|110\rangle\langle 1R1| + 2|110\rangle\langle R1R| - |1R0\rangle\langle 1R1| + |1RR\rangle\langle RR0| - |R00\rangle\langle R01|+|R1R\rangle\langle RR0|  \Big) \\
		& +\frac{\Omega_1^2}{2\Delta_R} \Big( |011\rangle\langle 0RR| - |01R\rangle\langle 0R1| - |11R\rangle\langle 1R1| + |10R\rangle\langle R01| + |101\rangle\langle R0R| + |110\rangle\langle RR0| \\
		& \quad + |111\rangle\langle 1RR| + |111\rangle\langle R1R| + |111\rangle\langle RR1| - |11R\rangle\langle R11| - |1R0\rangle\langle R10| - |1R1\rangle\langle R11| \Big) \\
		& + \frac{\Omega_1^2}{4\Delta_R} \Big( |1RR\rangle\langle R1R| + |1RR\rangle\langle RR1|+ |R1R\rangle\langle RR1| \Big) \\
		& + \frac{\Omega_1}{2} \Big( |11R\rangle\langle RRR| + |R1R\rangle\langle RRR| + |RR1\rangle\langle RRR| \Big) + \frac{\Omega_0}{2} |RR0\rangle\langle RRR| + \text{H.c.}
	\end{aligned}
\end{equation}
\end{widetext}

The equations include all coupling terms between the single- and double-excitation states, as well as the corresponding diagonal terms, providing a complete theoretical foundation for the subsequent high-frequency approximation. After performing the rotating-wave approximation, the rapidly varying terms in the Hamiltonian can be partially eliminated. We find that the effective Hamiltonian cannot be derived directly; therefore, we proceed with an interaction-picture transformation, selecting the transformation operator $\hat{U}_2(t) = e^{-i\hat{H}_0 t}$. Through the transformation $\hat{H}_{full}^{(3)}= \hat{U}_2^\dagger(t) \hat{H}_{full}^{(2)} \hat{U}_2(t) - i \hat{U}_2^\dagger(t) \dot{\hat{U}}_2(t)$, and after applying the rotating-wave approximation to neglect the high-frequency rapidly varying terms, we obtain the effective Hamiltonian $\hat{H}_{full}^{(3)}= \hat{H}_c + \hat{H}_d$. Here, the diagonal term is
\begin{widetext}
\begin{equation}
	\begin{aligned}
		\hat{H}_c =& \frac{\Omega_0^2}{4\Delta_R} \ket{000}\bra{000}
		+ \frac{\Omega_1^2}{4\Delta_R} \ket{001}\bra{001}
		- \frac{\Omega_1^2 + \Omega_0^2}{4\Delta_R} \ket{00R}\bra{00R} 
		+ \left( \frac{\Omega_1^2\Omega_0^2}{4\Delta_R^3} + \frac{\Omega_1^2 + \Omega_0^2}{4\Delta_R} \right) \ket{010}\bra{010} \\
		&+ \left( \frac{\Omega_1^2}{2\Delta_R} + \frac{\Omega_1^4}{4\Delta_R^3} \right) \ket{011}\bra{011}
		- \frac{2\Omega_1^2 + \Omega_0^2}{4\Delta_R} \ket{01R}\bra{01R}
		- \frac{\Omega_1^2 + \Omega_0^2}{4\Delta_R} \ket{0R0}\bra{0R0}
		- \frac{\Omega_1^2}{2\Delta_R} \ket{0R1}\bra{0R1} \\
		&+ \left[ \frac{2\Omega_1^2 + \Omega_0^2}{4\Delta_R} - \frac{\Omega_1^2(\Omega_1^2 + \Omega_0^2)}{4\Delta_R^3} \right] \ket{0RR}\bra{0RR}
		+ \left( \frac{\Omega_1^2\Omega_0^2}{4\Delta_R^3} + \frac{\Omega_1^2 + \Omega_0^2}{4\Delta_R} \right) \ket{100}\bra{100}
		+ \left( \frac{\Omega_1^2}{2\Delta_R} + \frac{\Omega_1^4}{4\Delta_R^3} \right) \ket{101}\bra{101} \\
		&- \frac{2\Omega_1^2 + \Omega_0^2}{4\Delta_R} \ket{10R}\bra{10R} 
		+ \left( \frac{\Omega_1^4 + 2\Omega_1^2\Omega_0^2}{4\Delta_R^3} + \frac{2\Omega_1^2 + \Omega_0^2}{4\Delta_R} \right) \ket{110}\bra{110} 
		+ \left( \frac{3\Omega_1^2}{4\Delta_R} + \frac{3\Omega_1^4}{4\Delta_R^3} \right) \ket{111}\bra{111}\\
		&- \frac{3\Omega_1^2 + \Omega_0^2}{4\Delta_R} \ket{11R}\bra{11R} 
		- \frac{2\Omega_1^2 + \Omega_0^2}{4\Delta_R} \ket{1R0}\bra{1R0}
		+ \left[ \frac{2\Omega_1^2 + \Omega_0^2}{4\Delta_R} - \frac{\Omega_1^2(\Delta_R^2 + \Omega_1^2 + \Omega_0^2)}{4\Delta_R^3} \right] \ket{1RR}\bra{1RR} \\
		&- \frac{3\Omega_1^2}{4\Delta_R} \ket{1R1}\bra{1R1} - \frac{\Omega_1^2 + \Omega_0^2}{4\Delta_R} \ket{R00}\bra{R00}
		- \frac{\Omega_1^2}{2\Delta_R} \ket{R01}\bra{R01} 
		+ \left[ \frac{2\Omega_1^2 + \Omega_0^2}{4\Delta_R} - \frac{\Omega_1^2(\Omega_1^2 + \Omega_0^2)}{4\Delta_R^3} \right] \ket{R0R}\bra{R0R} \\
		&- \frac{2\Omega_1^2 + \Omega_0^2}{4\Delta_R} \ket{R10}\bra{R10}
		- \frac{3\Omega_1^2}{4\Delta_R} \ket{R11}\bra{R11} 
		+ \left[ \frac{2\Omega_1^2 + \Omega_0^2}{4\Delta_R} - \frac{\Omega_1^2(\Delta_R^2 + \Omega_1^2 + \Omega_0^2)}{4\Delta_R^3} \right] \ket{R1R}\bra{R1R} \\
		&+ \left( \frac{\Omega_1^2}{2\Delta_R} - \frac{\Omega_0^2\Delta_R^2 + \Omega_1^4}{4\Delta_R^3} \right) \ket{RR0}\bra{RR0} 
		+ \left[ \frac{\Omega_1^2}{2\Delta_R} - \frac{\Omega_1^2(\Delta_R^2 + \Omega_1^2)}{4\Delta_R^3} \right] \ket{RR1}\bra{RR1}
		+ \frac{3\Omega_1^2 + \Omega_0^2}{4\Delta_R} \ket{RRR}\bra{RRR},
	\end{aligned}
\end{equation}
\end{widetext}
The off-diagonal term is
\begin{widetext}
\begin{equation}
	\begin{aligned}
		\hat{H}_d =& \frac{\Omega_1 \Omega_0}{4\Delta_R} \Big(
		|000\rangle\langle 001| - |0R0\rangle\langle 0R1| - |1R0\rangle\langle 1R1| - |R00\rangle\langle R01| - |R10\rangle\langle R11|-|RR0\rangle\langle RR1| \\
		&- 2|01R\rangle\langle 0R0| - 2|11R\rangle\langle 1R0| - 2|10R\rangle\langle R00| + 2|11R\rangle\langle R10| \Big) \\
		&- \frac{\Omega_1^2}{2\Delta_R} \Big( |01R\rangle\langle 0R1| + |11R\rangle\langle 1R1| + |10R\rangle\langle R01| + |11R\rangle\langle R11| +  |1R0\rangle\langle R10| + |1R1\rangle\langle R11| \Big) \\
		&+ \left( \frac{\Omega_1\Omega_0}{4\Delta_R} + \frac{\Omega_1^3\Omega_0}{4\Delta_R^3} \right) \big(|010\rangle\langle 011| + |100\rangle\langle 101|\big) + \left(\frac{\Omega_1\Omega_0}{4\Delta_R} + \frac{\Omega_1^3\Omega_0}{2\Delta_R^3} \right) |110\rangle\langle 111| \\
		&+\left[ \frac{\Omega_1^2}{4\Delta_R} - \frac{\Omega_1^2(\Delta_R^2+\Omega_1^2)}{4\Delta_R^3} \right]\big(|R1R\rangle\langle RR1| + |1RR\rangle\langle RR1|\big) 
          + \left[ \frac{\Omega_1^2}{4\Delta_R} - \frac{\Omega_1^2(\Delta_R^2+\Omega_1^2+\Omega_0^2)}{4\Delta_R^3} \right] |1RR\rangle\langle R1R| \\
		&+ \left[ \frac{\Omega_1\Omega_0}{4\Delta_R} - \frac{\Omega_1\Omega_0(\Delta_R^3+\Omega_1^2)}{4\Delta_R^3} \right] \big(|R1R\rangle\langle RR0| + |1RR\rangle\langle RR0|\big) \\
		&+ \frac{3\Omega_1^2\Omega_0}{4\Delta_R^2} |110\rangle\langle RRR| + \frac{3\Omega_1^2}{4\Delta_R^2} |111\rangle\langle RRR| + \text{H.c.}.
	\end{aligned}
\end{equation}
\end{widetext}
and eliminate all single-excitation states (such as $\ket{0R0}$, $\ket{0R1}$, $\ket{1R0}$, $\ket{1R1}$, $\ket{R00}$, $\ket{R01}$, $\ket{R10}$, $\ket{R11}$) and double-excitation states (such as $\ket{RR0}$, $\ket{RR1}$, $\ket{R0R}$, $\ket{R1R}$, $\ket{0RR}$, $\ket{1RR}$) as well as the ineffective coupling processes, since these terms are not included in the initial state and do not couple with the zero-excitation and triple-excitation subspaces, the Hamiltonian is given by
\begin{widetext}
	\begin{equation}
		\begin{aligned}
			\hat{H}_{eff}^{(1)} =& \frac{\Omega_0^2}{4\Delta_R} \ket{000}\bra{000}
			+ \frac{\Omega_1^2}{4\Delta_R} \ket{001}\bra{001}
			+ \left( \frac{\Omega_1^2\Omega_0^2}{4\Delta_R^3} + \frac{\Omega_1^2 + \Omega_0^2}{4\Delta_R} \right) \ket{010}\bra{010}
			+ \left( \frac{\Omega_1^2}{2\Delta_R} + \frac{\Omega_1^4}{4\Delta_R^3} \right) \ket{011}\bra{011} \\
			&+ \left( \frac{\Omega_1^2\Omega_0^2}{4\Delta_R^3} + \frac{\Omega_1^2 + \Omega_0^2}{4\Delta_R} \right) \ket{100}\bra{100}
			+ \left( \frac{\Omega_1^2}{2\Delta_R} + \frac{\Omega_1^4}{4\Delta_R^3} \right) \ket{101}\bra{101} 
			+ \left( \frac{\Omega_1^4 + 2\Omega_1^2\Omega_0^2}{4\Delta_R^3} + \frac{2\Omega_1^2 + \Omega_0^2}{4\Delta_R} \right) \ket{110}\bra{110} \\
			&+ \left( \frac{3\Omega_1^2}{4\Delta_R} + \frac{3\Omega_1^4}{4\Delta_R^3} \right) \ket{111}\bra{111}
			+ \frac{3\Omega_1^2 + \Omega_0^2}{4\Delta_R} \ket{RRR}\bra{RRR} 
			+ \frac{3\Omega_1^2\Omega_0}{4\Delta_R^2} \left( \ket{110}\bra{RRR} + \ket{RRR}\bra{110} \right) \\
			&+ \frac{3\Omega_1^3}{4\Delta_R^2} \left( \ket{111}\bra{RRR} + \ket{RRR}\bra{111} \right).
		\end{aligned}
	\end{equation}
\end{widetext}
Ignoring the high-frequency oscillatory terms, the effective Hamiltonian $\hat{H}_{\mathrm{eff}}$ of the system can be obtained, as shown in Eq.~\eqref{eq:eff_hamiltonian}.
\end{appendix}

\end{document}